\documentclass{file}
\usepackage{pat}
\usepackage{paralist}
\usepackage{dsfont}  
\usepackage[utf8x]{inputenc}
\usepackage{skull}
\usepackage{paralist}
\usepackage{graphicx}
\usepackage{subcaption}
\usepackage{centernot}
\usepackage{mathtools}
\usepackage{thmtools}
\usepackage{hyperref}
\usepackage[table]{xcolor}
\usepackage{stmaryrd,tikz}
\usetikzlibrary{calc}
\usepackage{graphicx}
\usepackage{booktabs}
\usepackage{listings}
\usepackage{pifont}%
\usepackage[normalem]{ulem}
\usepackage{cancel,float}
\usepackage{comment}
\newenvironment{clmproof}{\begin{proof}[Proof of Claim:]}{\end{proof}}
\usepackage{todonotes}
\usepackage{mathdots}
\usepackage{bm}
\usepackage{etoolbox}
\definecolor{maroon}{rgb}{0.5, 0.0, 0.0}
\definecolor{darkblue}{rgb}{0.0, 0.0, 0.55}

\usepackage[longnamesfirst,numbers,sort&compress]{natbib}

\usepackage[mathlines]{lineno}
\newcommand*\patchAmsMathEnvironmentForLineno[1]{%
 \expandafter\let\csname old#1\expandafter\endcsname\csname #1\endcsname
 \expandafter\let\csname oldend#1\expandafter\endcsname\csname end#1\endcsname
 \renewenvironment{#1}%
    {\linenomath\csname old#1\endcsname}%
    {\csname oldend#1\endcsname\endlinenomath}}%
\newcommand*\patchBothAmsMathEnvironmentsForLineno[1]{%
 \patchAmsMathEnvironmentForLineno{#1}%
 \patchAmsMathEnvironmentForLineno{#1*}}%
\AtBeginDocument{%
\patchBothAmsMathEnvironmentsForLineno{equation}%
\patchBothAmsMathEnvironmentsForLineno{align}%
\patchBothAmsMathEnvironmentsForLineno{flalign}%
\patchBothAmsMathEnvironmentsForLineno{alignat}%
\patchBothAmsMathEnvironmentsForLineno{gather}%
\patchBothAmsMathEnvironmentsForLineno{multline}%
}

\definecolor{brightmaroon}{rgb}{0.76, 0.13, 0.28}
\definecolor{linkblue}{rgb}{0, 0.337, 0.227}
\newcommand{\NP}{\mathsf{NP}}
\newcommand{\coNP}{\mathsf{coNP}}
\newcommand{\DP}{\mathsf{DP}}
\newcommand{\ExactMPF}{\textnormal{\textsc{Exact-MPF}}}
\newcommand{\PMMPF}{\textnormal{\textsc{PM-MPF}}}

\newcommand{\PrimeMPF}{\textnormal{\textsc{Prime-MPF}}}
\newcommand{\NonPrimeMPF}{\textnormal{\textsc{Nonprime-MPF}}}
\newcommand{\StrictPrimeMPF}{\textnormal{\textsc{Strict-Prime-MPF}}}
\newcommand{\FPFInv}{\textnormal{\textsc{FPFInv}}}
\newcommand{\diag}{\operatorname{diag}}
\newcommand{\Aut}{\operatorname{Aut}}

\newrobustcmd{\onesub}{\mathord{\includegraphics{one-sub}}}
\newrobustcmd{\leftup}{\mathord{\includegraphics{left-up}}}
\makeatletter
\newcommand{\xMapsto}[2][]{\ext@arrow 0599{\Mapstofill@}{#1}{#2}}
\def\Mapstofill@{\arrowfill@{\Mapstochar\Relbar}\Relbar\Rightarrow}
\makeatother

\title{\MakeUppercase{Matrix Product Factorizations: Complexity and Randomness}}
\author{
Prosenjit Bose, Anil Maheshwari, Bobby Miraftab, and Fatemeh Mohammadi Mohammadi}

\date{}

\begin{document}

\maketitle

\begin{abstract}
A graph $G$ admits a \emph{matrix product factorization} (MPF) if there are
graphs $H$ and $K$ on $V(G)$ such that $A_G=A_HA_K$, where $A_X$ denotes the
adjacency matrix of $X$. We study the computational complexity of MPFs and
their behaviour in random graphs. We prove that deciding whether a graph has
an MPF is $\mathsf{NP}$-complete, and that this remains true when one factor
is required to be a perfect matching. Both problems stay
$\mathsf{NP}$-complete for connected bipartite Eulerian graphs of girth eight
and minimum degree two that are $2$-degenerate. A graph is \emph{prime} if
every MPF of it has a perfect-matching factor. We prove that recognizing
prime graphs is $\mathsf{coNP}$-complete, even for connected bipartite
Eulerian graphs that are given together with a factorization. Recognizing
graphs that are factorable and prime lies in $\mathsf{DP}$ and is both
$\mathsf{NP}$-hard and $\mathsf{coNP}$-hard. For the random graph $G(n,p)$,
we show that $G(n,p)$ is factorable with probability tending to one only if
$\min\{p,1-p\}=o(n^{-2})$. For $p=o(n^{-4/3})$, we determine the probability
that $G(n,p)$ is factorable up to an additive $o(1)$ term. It shows that the
parities of the number of edges and of the number of paths of length two are
asymptotically independent.
\end{abstract}

\noindent\textbf{Keywords:}
Matrix product factorization, adjacency matrix,
$\NP$-completeness, perfect matching, $\coNP$-completeness, fixed-point-free involution, random graph.

\medskip
\noindent\textbf{2020 Mathematics Subject Classification:}
Primary 05C50, 68Q17; Secondary 05C80, 15A23.

\section*{AI disclosure}

OpenAI’s ChatGPT was used during the development of this
work to assist with language editing,  and the
formulation and checking of some computational arguments. 
AI-generated suggestions were not accepted without verification. All results, proofs, computations, bibliographic information, and claims in the final manuscript were checked by the authors, who take full responsibility for the content.


\section{Introduction}\label{sec:intro}

Let $H$ and $K$ be graphs on a common labelled vertex set $V$.
For $u,v\in V$, the $(u,v)$-entry of $A_HA_K$ is the number of vertices
$w$ with $uw\in E(H)$ and $wv\in E(K)$, that is, the number of walks of
length two from $u$ to $v$ whose first edge lies in $H$ and whose second
edge lies in $K$.
In general this product is neither symmetric nor a $0$-$1$ matrix.
Prasad, Sudhakara, Sujatha and Vinay
\cite{PrasadSudhakaraSujathaVinay2013} introduced the \defin{matrix product
of graphs} and studied when such a product is \defin{graphical}, that is,
equal to the adjacency matrix of a graph.
This started a line of work on graphical products of graph matrices,
including the modulo-$2$ product \cite{PrasadSudhakaraSujathaSoumya2014},
matrix equations of graphs \cite{BhatPrasadSudhakara2016},
commuting decompositions of complete multipartite graphs obtained from such
products \cite{BhatSudhakara2018},
an algorithm deciding, for a given graph $G$, whether some graph $H$ makes
$A_GA_H$ graphical \cite{BhatSudhakaraVinay2022},
and further products of graph matrices \cite{SudhakaraMadhusudananBhat2023}.

This paper concerns the inverse problem: given a graph $G$, are there graphs $H$ and $K$ on $V(G)$ such that $A_G=A_HA_K$?
Such an identity is a \defin{matrix product factorization} (MPF) of $G$.
Because adjacency matrices are symmetric, the two factors of an MPF
commute, so every MPF consists of a pair of commuting graphs in the sense
of \cite{AkbariMoazamiMohammadian2009,AkbariHerman2007}.
The systematic study of MPFs was initiated by Maghsoudi et al. \cite{MaghsoudiMiraftabSuda2025}.
They proved that every factorable graph has an even number of edges, that the only complete graphs with an MPF are the graphs $K_{4t+1}$, and that
the only complete bipartite graphs with an MPF are the graphs $K_{2a,2b}$.
They also showed that paths with at least one edge, wheels,
and friendship graphs have no MPF, whereas every hypercube
$Q_d$, with $d\ge2$, admits an MPF.
They also raised a question on trees.
Akbari, et al. \cite{AkbariFanHuMiraftabWang2025}
developed spectral methods relating the connectivity, bipartiteness and
regularity of a graph to those of its factors, and showed that no tree
with at least one edge has an MPF, answering that question.

MPFs have since been studied from several further directions, see \cite{MiraftabRadjaviSuda2026,HermanMiraftabCayley, HermanMiraftabSchemes}.
Akbari, et al. \cite{AkbariElahimaneshMiraftab2025}
characterized when a prescribed perfect matching is a factor, in terms of
fixed-point-free involutory automorphisms (\Cref{lem:pm-criterion}).
They also introduced prime graphs, proved that the components of a factorable forest without isolated vertices pair up into isomorphic pairs.
An approximate version, in which $A_HA_K$ may differ from $A_G$ in a vanishing proportion of entries, was studied by Maghsoudi et al. \cite{MaghsoudiMiraftabSuda2026eps,MiraftabSuda2026Schur}, see also \cite{AkbariMaghsoudiMiraftabFrac}.

These results concern specific graph classes, and the algorithmic question
has remained open: how hard is it to decide whether a given graph has an
MPF?
A factorization can be verified by one matrix multiplication, so the
problem lies in $\NP$.
The criterion of \cite{AkbariElahimaneshMiraftab2025} relates
factorizations with a perfect-matching factor to fixed-point-free
involutory automorphisms.
Lubiw \cite{Lubiw1981} proved that deciding whether a graph has a
fixed-point-free automorphism is $\NP$-complete, and Abiad, Coutinho, Juliano, dos Santos and Zeijlemaker \cite{AbiadEtAl2026} showed that $\FPFInv$, the problem of deciding whether a graph has a fixed-point-free involutory automorphism, remains $\NP$-hard on several restricted classes, including bipartite graphs and subdivided graphs.
This suggests that factorability is hard.
To turn it into a reduction, two obstacles must be removed: a graph may have factorizations in which neither factor is a perfect matching, and a
fixed-point-free involution may fix an edge setwise.
The present paper determines the complexity of factorability and of primeness, and the probability that a sparse random graph is factorable.

\subsection*{Our results}

\paragraph{Exact factorization.}
Let $\ExactMPF$ be the problem of deciding whether a graph has an MPF, and
$\PMMPF$ the problem of deciding whether it has an MPF with a
perfect-matching factor.
We show in \Cref{thm:exact-npc} that both problems are $\NP$-complete, even
for connected bipartite Eulerian graphs of girth eight and minimum degree
two that are $2$-degenerate and are full one-subdivisions of connected
bipartite graphs.
The reduction is from $\FPFInv$.
Starting from the doubled incidence graph of \cite{AbiadEtAl2026}, we take
its full one-subdivision.
The resulting graph is connected and $C_4$-free, hence prime by
\Cref{cor:connected-c4-prime}.
It is therefore factorable exactly when it has a perfect-matching factor,
which by \Cref{lem:pm-criterion} happens exactly when it has a
fixed-point-free involutory automorphism.
As consequences (\Cref{cor:exact-consequences}), recognizing
nonfactorable graphs is $\coNP$-complete, factorability remains
$\NP$-complete under the promise that the input graph is prime,
and deciding whether a perfect-matching factor exists is
$\NP$-complete, whereas testing a specified perfect matching
takes polynomial time (\Cref{prop:specified-matching}).

\paragraph{Prime factorization.}
Let $\NonPrimeMPF$ be the problem of deciding whether a graph has an MPF in
which neither factor is a perfect matching, and let $\PrimeMPF$ be its
complement.
In \Cref{thm:nonprime-npc} we show that $\NonPrimeMPF$ is $\NP$-complete,
so recognizing prime graphs is $\coNP$-complete.
Hardness holds even when the input is given together with a
factorization, is bipartite and $C_4$-free, has minimum degree at least
two, and consists of two isomorphic components.
Two components are needed for this construction, since connected
$C_4$-free graphs are prime by \Cref{cor:connected-c4-prime}.
For connected graphs we use a different gadget: from a graph $X$ we form
the corona $X\circ K_1$ and replace every vertex by two nonadjacent twins.
By \Cref{lem:corona-twin-connector}, the resulting graph is always
factorable, and it is nonprime exactly when $X$ has a fixed-point-free
involutory automorphism.
This yields \Cref{thm:connected-prime}: $\NonPrimeMPF$ is $\NP$-complete
and $\PrimeMPF$ is $\coNP$-complete on connected bipartite Eulerian graphs
of minimum degree two, again for factorable inputs given with a
factorization.
Finally, deciding whether a graph is strictly prime, that is, factorable
and prime, lies in the class $\DP$ of Papadimitriou and Yannakakis
\cite{PapadimitriouYannakakis1984} and is both $\NP$-hard and
$\coNP$-hard (\Cref{cor:strict-prime}).

\paragraph{Random graphs.}
Let $G\sim G(n,p)$ and $N=\binom n2$.
Since every factorable graph has an even number of edges
\cite{MaghsoudiMiraftabSuda2025}, $G$ is factorable with probability at
most $\bigl(1+(1-2p)^N\bigr)/2$.
Consequently, $G$ can be factorable with probability tending to one only
if $\min\{p,1-p\}=o(n^{-2})$.
In the sparse range we determine this probability asymptotically.
\Cref{main_2} shows that if $p=o(n^{-4/3})$, then
\[
\Pr(G\text{ is MPF})
=\frac{\bigl[1+(1-2p)^N\bigr]\bigl[1+e^{-2\lambda}\bigr]}{4}+o(1),
\qquad
\lambda=n\binom{n-1}{2}p^2,
\]
where $\lambda$ is the expected number of wedges, that is, pairs of edges
with a common endpoint.
In this range $G$ is, with high probability, a disjoint union of copies of
$K_1$, $K_2$ and $P_3$ (compare \cite{ErdosRenyi1960}), and such a graph is
factorable if and only if both its number of edges and its number of
wedges are even (\Cref{lem:small-forest-mpf}).
The theorem therefore says that these two parities are asymptotically
independent.
In particular, the probability that $G$ is factorable tends to $1$ when
$p=o(n^{-2})$, to $1/2$ when $n^{-2}\ll p\ll n^{-3/2}$, and to $1/4$ when
$n^{-3/2}\ll p=o(n^{-4/3})$.
The main step is an estimate of $\mathbb E\bigl[(-1)^W\bigm| |E(G)|=m\bigr]$,
where $W$ is the number of wedges, obtained by adding the $m$ edges one at
a time.

\paragraph{Organization.}
\Cref{sec:prelim} contains the definitions and the results from earlier
work that we use.
\Cref{sec:npcompletness} proves the $\NP$-completeness of exact factorization, and
\Cref{sec:prime} treats prime factorization.
\Cref{sec:random} contains the results on random graphs, and
\Cref{sec:open} lists open problems.

\section{Preliminaries}\label{sec:prelim}

All graphs are finite and simple.
Graphs occurring in the same matrix product have the same labelled vertex
set, and $A_G$ denotes the adjacency matrix of a graph $G$.
For graphs $H$ and $K$ on a common vertex set $V$ and for $u,v\in V$,
\[
(A_HA_K)_{uv}=\bigl|\{w\in V: uw\in E(H)\text{ and }wv\in E(K)\}\bigr|.
\]

\begin{defn}
A graph $G$ is \defin{exactly matrix-product factorable}, or \defin{MPF}
for short, or simply \defin{factorable}, if there are simple graphs $H$ and
$K$ on $V(G)$ such that $A_G=A_HA_K$.
We call the identity $A_G=A_HA_K$ a \defin{factorization} of $G$, and $H$
and $K$ its \defin{factors}.
\end{defn}

Since $A_G$, $A_H$ and $A_K$ are symmetric, every factorization satisfies
\[
        A_HA_K=A_G=A_G^{\mathsf T}=A_KA_H.
        \tag{2.1}\label{eq:commute}
\]
Thus the factors commute, and they may be exchanged.

For a factorization $A_G=A_HA_K$, we write $H\oplus K$ for the
two-edge-coloured union of $H$ and $K$, in which every edge keeps the
colour of the factor it belongs to.
A graph is \defin{$C_4$-free} if it contains no $4$-cycle as a subgraph;
the cycle need not be induced.

\begin{defn}[{\cite[Definition~3.12]{AkbariElahimaneshMiraftab2025}}]
A graph $G$ is \defin{prime} if, in every factorization $A_G=A_HA_K$, at
least one of $H$ and $K$ is a perfect matching.
\end{defn}

In particular, a graph without a factorization is prime vacuously.
To separate the two situations, we use the following terms.

\begin{defn}
A graph is \defin{strictly prime} if it is both factorable and prime.
It is \defin{nonprime} if it has a factorization in which neither factor
is a perfect matching.
\end{defn}

Every graph is therefore exactly one of the following: nonfactorable,
strictly prime, or nonprime.

An automorphism is \defin{fixed-point-free} if it moves every vertex, and
it is an \defin{involution} if it has order exactly two.
An automorphism $\tau$ \defin{fixes the edge $uv$ setwise} if
$\{\tau(u),\tau(v)\}=\{u,v\}$.
A perfect matching $M$ on $V(G)$ determines the fixed-point-free
involution of $V(G)$ that maps every vertex to its partner in $M$, and
$A_M$ is the permutation matrix of this involution.

\begin{lem}[{\cite[Theorem~3.4]{AkbariElahimaneshMiraftab2025}}]
\label{lem:pm-criterion}
Let $M$ be a specified perfect matching on $V(G)$, and let $P=A_M$.
There is a graph $K$ such that $A_G=PA_K$ if and only if the
fixed-point-free involution represented by $P$ is an automorphism of $G$
and fixes no edge of $G$ setwise.
\end{lem}

For a fixed-point-free involution $\tau$, an edge is fixed setwise
precisely when it has the form $v\tau(v)$.

\begin{prop}
\label{prop:specified-matching}
Given a graph $G$ and a specified perfect matching $M$ on $V(G)$, one can
decide in polynomial time whether $M$ is a factor of $G$.
\end{prop}

\begin{proof}
Let $\tau$ be the involution defined by $M$.
By \Cref{lem:pm-criterion}, it suffices to check that
\[
 uv\in E(G)\quad\Longleftrightarrow\quad
 \tau(u)\tau(v)\in E(G)
\]
for all $u,v\in V(G)$, and that $v\tau(v)\notin E(G)$ for every
$v\in V(G)$.
Given the adjacency matrix of $G$, these tests take $O(|V(G)|^2)$ time.
\end{proof}

The following result is established in the proof of
\cite[Lemma~4.2]{AkbariElahimaneshMiraftab2025}.

\begin{thm}
\label{thm:local-orientation}
Let $G$ be a $C_4$-free graph without isolated vertices, and suppose
that $A_G=A_HA_K$.
For every connected component $Q$ of $H\oplus K$, at least one of $H[Q]$
and $K[Q]$ is a perfect matching of $Q$; both may be perfect matchings.

Moreover, every connected component of $G$ is contained in a component of
$H\oplus K$.
Consequently, every component of $H\oplus K$ is a union of connected
components of $G$.
\end{thm}

The second part holds for every factorization: if $uv\in E(G)$, then
$(A_HA_K)_{uv}=1$, so there is a vertex $w$ with $uw\in E(H)$ and
$wv\in E(K)$, and hence $u$ and $v$ lie in the same component of
$H\oplus K$.

\begin{cor}
\label{cor:connected-c4-prime}
Every connected $C_4$-free graph without isolated vertices is prime.
\end{cor}

\begin{proof}
Let $A_G=A_HA_K$ be a factorization.
Since $G$ is connected, the second part of \Cref{thm:local-orientation}
implies that $H\oplus K$ has a single component, containing all of
$V(G)$.
By the first part, one of $H$ and $K$ is a perfect matching on $V(G)$.
\end{proof}

Connectivity cannot be dropped in \Cref{cor:connected-c4-prime}.
If $X$ is a factorable connected $C_4$-free graph of minimum degree at least two, then the disjoint union of two copies of $X$ is $C_4$-free and nonprime, see the proof of \Cref{thm:nonprime-npc}.

\section{NP-completeness of exact factorization}\label{sec:npcompletness}

We consider the following decision problem:
\[
\begin{array}{ll}
\FPFInv\\[1mm]
\textit{Instance:} & \text{a finite simple graph }X;\\
\textit{Question:} & \text{does $X$ admit a fixed-point-free
involutory automorphism?}
\end{array}
\]
Assume that 
\[
\begin{aligned}
\ExactMPF
   &=\{G:\text{$G$ is factorable}\},\\
\PMMPF
   &=\{G:\text{$G$ has a factorization with a perfect-matching factor}\}.
\end{aligned}
\]

The hardness construction in
\cite{AbiadEtAl2026} refines Lubiw's fixed-point-free-automorphism
construction \cite{Lubiw1981}.  We next give the complete specialized
reduction needed here.

\subsection{The reduction graph}

For a simple graph X, since $\Aut(X)=\Aut(\overline X)$, and the complement of a disconnected graph is connected, apart from the finitely many
inputs of order less than three, we may define $Y$ as below.
\[
Y=
\begin{cases}
X,&\text{if $X$ is connected},\\
\overline X,&\text{otherwise}.
\end{cases}
\tag{3.2}\label{eq:connected-preprocess}
\]
The graph $Y$ is connected and
\[
                 X\in\FPFInv\quad\Longleftrightarrow\quad
                 Y\in\FPFInv.
                 \tag{3.3}\label{eq:preprocess-equiv}
\]

Let $Y=(V,E)$ be connected, with $|V|\geq3$.  Its
\defin{doubled incidence graph} $D(Y)$ is defined by
$V(D(Y))=V\mathbin{\sqcup}(E\times\{1,2\})$
and $E(D(Y))=\{\{v,(e,i)\}:v\in e,\ e\in E,\ i\in\{1,2\}\}$, where $\sqcup$ denotes the disjoint union.
Finally, let $L(Y)=S_1(D(Y))$ be the full one-subdivision of $D(Y)$.  
This is the case $k=1$ of Constructions~2.4 and~2.6 in \cite{AbiadEtAl2026}.

\begin{figure}[H]
    \centering
    \begin{subfigure}[b]{0.32\textwidth}
        \centering
        \includegraphics[scale=0.4]{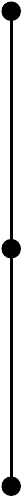}
        \caption{Initial graph $Y=P_3.$}
        \label{fig:stepA}
    \end{subfigure}
    \hfill
    \begin{subfigure}[b]{0.32\textwidth}
        \centering
        \includegraphics[scale=0.4]{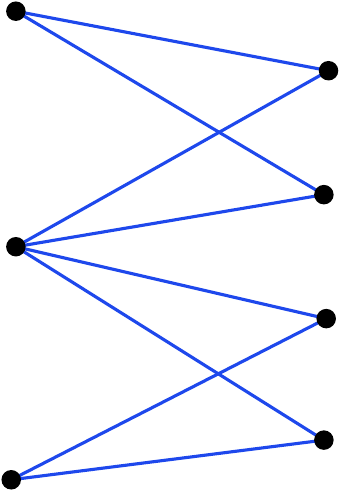}
        \caption{Double incidence graph $D(P_3).$}
        \label{fig:stepB}
    \end{subfigure}
    \hfill
    \begin{subfigure}[b]{0.32\textwidth}
        \centering
        \includegraphics[scale=0.4]{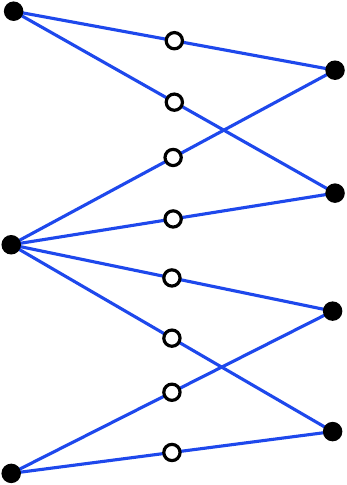}
        \caption{Full sub-division $L(P_3).$}
        \label{fig:stepC}
    \end{subfigure}

    \caption{
    An example of the reduction graph.} 
    \label{fig:3-reduction}
\end{figure}

We now handle inputs of order less than three explicitly: map a
positive input to $L(C_4)$ and a negative input to $L(P_3)$.
The graph $C_4$ has a fixed-point-free involution, whereas $P_3$
does not.  Hence \Cref{lem:construction-audit} below shows that these
are respectively fixed positive and negative outputs having all the
required structural properties.
\begin{lem}[]
\label{lem:construction-audit}
For every connected simple graph $Y$ of order at least three,
$L(Y)$ has the following properties:
\begin{enumerate}
\item $L(Y)$ is connected, simple, bipartite, and the full
one-subdivision of a connected bipartite graph.
\item Every vertex has positive even degree; in particular,
$\delta(L(Y))\geq2$.
\item $L(Y)$ has girth exactly eight and is $2$-degenerate.
\item Every automorphism of $L(Y)$ preserves $V(D(Y))$ and the set
of subdivision vertices separately.
\item Every fixed-point-free involution of $L(Y)$ fixes no edge
setwise.
\item
$Y\in\FPFInv\quad\Longleftrightarrow\quad L(Y)\in\FPFInv$.
\end{enumerate}
If $n=|V(Y)|$ and $m=|E(Y)|$, then one can see that 
$|V(L(Y))|=n+6m$, and $|E(L(Y))|=8m$.
\end{lem}

\begin{proof}
The graph $D(Y)$ is simple, connected, and bipartite, with parts $V$ and $E\times\{1,2\}$.
A full subdivision preserves connectedness and simplicity and is bipartite with parts
$V(D(Y))$ and $W\coloneqq \{s_f\colon f\in E(D(Y))\}$,
where $s_f$ is the vertex inserted into $f$.
For $v\in V$ and $(e,i)\in E\times\{1,2\}$,
$d_{D(Y)}(v)=2d_Y(v)$, $d_{D(Y)}(e,i)=2$.
A full subdivision preserves the degrees of old vertices and gives new vertices degree two.  
Since $Y$ is connected, all these degrees are positive and even. 
This proves \textup{(2)}.

A $4$-cycle in $L(Y)$ would imply the existence of two parallel edges in
the simple graph $D(Y)$.  Thus $L(Y)$ has no $C_4$.  It has no odd
cycles because it is bipartite, and a $6$-cycle would give a
triangle in the bipartite graph $D(Y)$.  Conversely, for every edge
$e=\{u,v\}$ of $Y$ exists the $4$-cycle
\[
                 u,(e,1),v,(e,2),u
\]
in $D(Y)$, which becomes an $8$-cycle in $L(Y)$, when subdivided.  Hence the
girth is exactly eight.  A full subdivision is $2$-degenerate because
if a subdivision vertex is in the chosen nonempty subgraph, then this vertex has degree at most two, and otherwise, since no two old vertices are connected, the subgraph has no edges. 

Since $Y$ is connected and has at least three vertices, it has a
vertex of degree at least two.  This vertex has degree at least four in $L(Y)$, while every vertex of $W$ has degree two.
A connected bipartite graph has a unique bipartition up to exchange,
so no automorphism can exchange $V(D(Y))$ and $W$, which proves \textup{(iv)}.  
Since every edge of $L(Y)$ joins these two invariant
sets, a fixed-point-free involution cannot fix an edge setwise, proving
\textup{(v)}.

To prove \textup{(vi)}, we first suppose that $\varphi$ is a fixed-point-free involution of $Y$, and we create a fixed-point-free involution of $L(Y)$.
We first extend $\varphi$ it to $D(Y)$ by
\[
 \widehat\varphi(v)=\varphi(v),\qquad
 \widehat\varphi(e,i)=(\varphi(e),3-i).
\]
Since $\widehat\varphi$ preserves the two parts of D(Y), and no edges' endpoints get mapped to themselves, it is a fixed-point-free involutory automorphism that fixes no edge setwise. 
We lift it to
$L(Y)$ by
\[
 \widetilde\varphi(a)=\widehat\varphi(a),\qquad
 \widetilde\varphi(s_f)=s_{\widehat\varphi(f)}.
\]
No old vertex is fixed, and no subdivision vertex is fixed because
$\widehat\varphi$ fixes no edge.  Therefore
$L(Y)\in\FPFInv$.

Conversely, let $\psi$ be a fixed-point-free involution of $L(Y)$.
By \textup{(iv)}, it preserves $V(D(Y))$.  Two old vertices are
adjacent in $D(Y)$ exactly when they have a common subdivision
neighbour in $L(Y)$, so
$\psi_{|_{V(D(Y))}}$ preserves adjacency in $D(Y)$ and therefore is a fixed-point-free involutory automorphism of
$D(Y)$.  The part $V$ in the bipartition of $D(Y)$ has
a vertex of degree at least four, while every vertex in
$E\times\{1,2\}$ has degree two.  Hence $V$ is invariant.  Finally,
two vertices $u,v\in V$ are adjacent in $Y$ exactly when they have
a common neighbour in $E\times\{1,2\}$.  Thus
$\psi_{|_V}$ is a fixed-point-free involutory automorphism of $Y$.
This proves \textup{(vi)}.

The graph $D(Y)$ has $n+2m$ vertices and $4m$ edges.  Its full
subdivision adds $4m$ vertices and doubles the number of edges,
giving the claimed size formulas.
\end{proof}
\begin{lem}[]
\label{lem:reduction-equivalence}
For every connected simple graph $Y$ of order at least three,
\[
\begin{split}
Y\in\FPFInv
&\quad\Longleftrightarrow\quad
L(Y)\text{ has a perfect-matching factor}\\
&\quad\Longleftrightarrow\quad
L(Y)\text{ is factorable}.
\end{split}
\]
\end{lem}

\begin{proof}
By \Cref{lem:construction-audit}(vi), one can see that $Y\in\FPFInv$ if and only if $L(Y)\in\FPFInv$.  Every fixed-point-free involution of $L(Y)$ is
fixed-edge-free by \Cref{lem:construction-audit}(v), so \Cref{lem:pm-criterion} implies this is a perfect-matching factor, and the converse is true by the same lemma. 
This proves the first equivalence.

If a graph has a perfect-matching factor, it is factorable.  
Conversely, since $L(Y)$ is connected and $C_4$-free, by \Cref{cor:connected-c4-prime}, we conclude that $L(Y)$ is prime, so any factorization of it contains a perfect-matching factor.
\end{proof}
\begin{lem}[{\cite[Theorem~5.1]{AbiadEtAl2026}}]
\label{lem:fpfinv-hard}
The problem $\FPFInv$ is $\NP$-hard.
\end{lem}

The problem also belongs to $\NP$ because checking the fixed points, order, and
adjacency preservation of an involutory permutation
takes polynomial time.  Thus
$\FPFInv$ is $\NP$-complete.
\begin{thm}
\label{thm:exact-npc}
$\ExactMPF$ and $\PMMPF$ are $\NP$-complete.  Both remain
$\NP$-complete for connected bipartite Eulerian graphs of girth
eight that have minimum degree two, are $2$-degenerate, and are full
one-subdivisions of connected bipartite graphs.
\end{thm}

\begin{proof}
Both problems belong to $\NP$. Indeed, for given graphs $H$ and $K$ on $V(G)$, the equality $A_G=A_HA_K$ can be verified in polynomial
time, as can the additional requirement for $\PMMPF$ that one of the factors is a perfect matching.

We prove that both problems are $\NP$-hard by polynomial-time reductions from $\FPFInv$, which is $\NP$-hard by \Cref{lem:fpfinv-hard}.
Let $X$ be an instance of $\FPFInv$.
If $|V(X)|\geq3$, define $Y$ by
\eqref{eq:connected-preprocess} and put $f(X)=L(Y)$.
If $|V(X)|<3$, determine directly whether $X\in\FPFInv$,
and set $f(X)=L(C_4)$ when $X\in\FPFInv$ and
$f(X)=L(P_3)$ otherwise.

For $|V(X)|\geq3$, \cref{eq:preprocess-equiv}(page 5) and
\Cref{lem:reduction-equivalence} give
\[
 X\in\FPFInv
 \quad\Longleftrightarrow\quad
 Y\in\FPFInv
 \quad\Longleftrightarrow\quad
 f(X)\in\PMMPF
 \quad\Longleftrightarrow\quad
 f(X)\in\ExactMPF.
\]
For $|V(X)|<3$, the same equivalence between membership of $X$ in $\FPFInv$ and membership of $f(X)$ in either the problem follows from \Cref{lem:reduction-equivalence}, since
$C_4\in\FPFInv$ and $P_3\notin\FPFInv$.
The graph $Y$ can be constructed in polynomial time.
Writing $n=|V(Y)|$ and $m=|E(Y)|$, the construction of $L(Y)$ creates $n+6m$ vertices and $8m$ edges by explicitly forming $D(Y)$ and subdividing each of its edges once. 
Since $m\leq\binom n2$, this construction also takes polynomial time. 
The outputs for inputs of order less than three have
constant size. 
Thus $f$ is a polynomial-time many-one
reduction to each of $\PMMPF$ and $\ExactMPF$.
By \Cref{lem:construction-audit}, every output of $f$ satisfies all the structural restrictions in the statement. 
Hence both problems are $\NP$-hard even under these restrictions.
\end{proof}

\begin{cor}
\label{cor:exact-consequences}
The following statements hold.
\begin{enumerate}
\item Nonfactorability is $\coNP$-complete.
\item Exact factorability remains $\NP$-complete under the promise that the input graph is prime.
\item Deciding whether a perfect-matching factor exists is NP-complete, whereas testing a specified perfect matching is polynomial-time solvable.
\end{enumerate}
\end{cor}

\begin{proof}
Part 1 follows by complementing $\ExactMPF$.
Every graph produced in \Cref{thm:exact-npc} is connected and
$C_4$-free, hence prime by \Cref{cor:connected-c4-prime} which proves 2.  
Part 3 is obtained by \Cref{thm:exact-npc,prop:specified-matching}.
\end{proof}

\section{The complexity of prime factorization}\label{sec:prime}

Formally, assume the following:
\[
\begin{aligned}
\NonPrimeMPF
   &=\{G:\text{$G$ has a factorization with neither factor a
                  perfect matching}\},\\
\PrimeMPF
   &=\overline{\NonPrimeMPF},\\
\StrictPrimeMPF
   &=\ExactMPF\cap\PrimeMPF.
\end{aligned}
\]

\begin{lem}[{\cite[Theorem~1, Corollary~2, and Theorem~7]
{PrasadSudhakaraSujathaVinay2013}}]
\label{lem:basic-product}
Suppose that $A_G=A_HA_K$.
Then the following holds:
\begin{enumerate}
\item $H$ and $K$ are edge-disjoint.
\item If two vertices are connected in $H$, then they have the same
degree in $K$.  Symmetrically, $H$-degree is constant on every
component of $K$.
\item For every $v\in V(G)$, we have  $d_G(v)=d_H(v)d_K(v)$.
\end{enumerate}
\end{lem}

\begin{thm}
\label{thm:nonprime-npc}
$\NonPrimeMPF$ is $\NP$-complete.  
Hardness holds even for graphs that
\begin{enumerate}
\item are bipartite and $C_4$-free;
\item have minimum degree at least two;
\item consist of exactly two isomorphic connected components; and
\item are assumed to be factorable, with a factorization supplied if desired.
\end{enumerate}
Consequently, $\PrimeMPF$ is $\coNP$-complete, even under the assumption of factorability.
\end{thm}

\begin{proof}
We first prove that Nonprimeness belongs to $\NP$. For given graphs $H$ and $K$ on $V(G)$, one can verify in polynomial time that $A_G=A_HA_K$ and that neither $H$ nor $K$ is a perfect matching.
Let $X$ be an instance produced by the reduction in
\Cref{thm:exact-npc}, we will now create a graph $Z$ for which we will prove
\[
       Z\in\NonPrimeMPF
       \quad\Longleftrightarrow\quad
       X\in\ExactMPF,
       \tag{4.1}\label{eq:double-equivalence}
\] 
and by \Cref{thm:exact-npc}, $\NP$-hardness will be proved for \NonPrimeMPF.
Next we set $A=A_X$, and let $Z=X_0\mathbin{\sqcup}X_1$
be the disjoint union of two labelled copies of $X$.  The graph $Z$ is always factorable, since the matrices below are adjacency matrices:
\[
 M=\begin{pmatrix}0&I\\ I&0\end{pmatrix},
 \qquad
 N=\begin{pmatrix}0&A\\ A&0\end{pmatrix}.
\]
$M$ is a perfect matching, and we have
\[
                  MN=
                  \begin{pmatrix}A&0\\0&A\end{pmatrix}
                  =A_Z.
                  \tag{4.2}\label{eq:standard-double-factor}
\]
By proving \eqref{eq:double-equivalence}, considering the construction of $Z$, the first three restrictions in the theorem follow from those on $x$, and \eqref{eq:standard-double-factor} provides the desired factorization.
To prove the equivalence \eqref{eq:double-equivalence}, suppose first that $X$ is factorable.  Since $X$ is connected and $C_4$-free, by \Cref{cor:connected-c4-prime}, there exists a factorization $A=BC$ in which, $B$ is a perfect
matching.  
The graph $X$ has minimum degree at least two, so \Cref{lem:basic-product}(3) shows that $C$ is not a perfect matching.  
It follows from \eqref{eq:commute} that $CB=A$.  Therefore, we obtain $D=\diag(B,C)$, $E=\diag(C,B)$
are adjacency matrices satisfying $DE=\diag(A,A)=A_Z$.
Neither $D$ nor $E$ is a perfect matching.  
Hence $Z$ is nonprime.
To prove the converse in \eqref{eq:double-equivalence}, suppose that $A_Z=A_HA_K$ is a nonprime factorization of $Z$.
We invoke \Cref{thm:local-orientation} on $H\oplus K$. 
If $H \oplus K$ were connected, the theorem would imply that at least one of $H$ and $K$ is a perfect matching, which is not the case since this is a nonprime factorization. 
Thus $H\oplus K$ has at least two connected components.
By \Cref{thm:local-orientation}, every component of $H\oplus K$ is a nonempty union of connected
components of $Z$, and $Z$ has exactly two connected components, so $H\oplus K$ has at most two
components, and therefore exactly two components. Each component must equal to one copy $X_i$.  
Neither factor has an edge between the copies. This means there exist block matrix representations for $A_H$ and $A_K$ as below
\[
    A_H = \begin{pmatrix}A_{H_0}&0\\0&A_{H_1}\end{pmatrix},\\
    A_K = \begin{pmatrix}A_{K_0}&0\\0&A_{K_1}\end{pmatrix},
\]
and since their product equals $A_Z$, we have
\[
    \begin{pmatrix}A&0\\0&A\end{pmatrix} = \begin{pmatrix}A_{H_0}A_{K_0}&0\\0&A_{H_1}A_{K_1}\end{pmatrix},
\]
which gives a factorization $A=A_{H_0}A_{K_0}$ for the graph $X$.  
We have proved $\NP$-hardness using \eqref{eq:double-equivalence}. 

Finally, $\PrimeMPF=\overline{\NonPrimeMPF}$, so prime recognition is $\coNP$-complete.  
Since all reduction outputs $Z$ are factorable,
the same is true the assumption of factorability.
\end{proof}
\begin{lem}[{\cite[Lemma~4.1]{AkbariElahimaneshMiraftab2025}}]
\label{lem:c4-dichotomy}
If $G$ is $C_4$-free, has no isolated vertices, and
$A_G=A_HA_K$, then $\min\{d_H(v),d_K(v)\}=1$ for every $v\in V(G)$.
\end{lem}

\begin{figure}[H]
\centering
\includegraphics[scale=0.7]{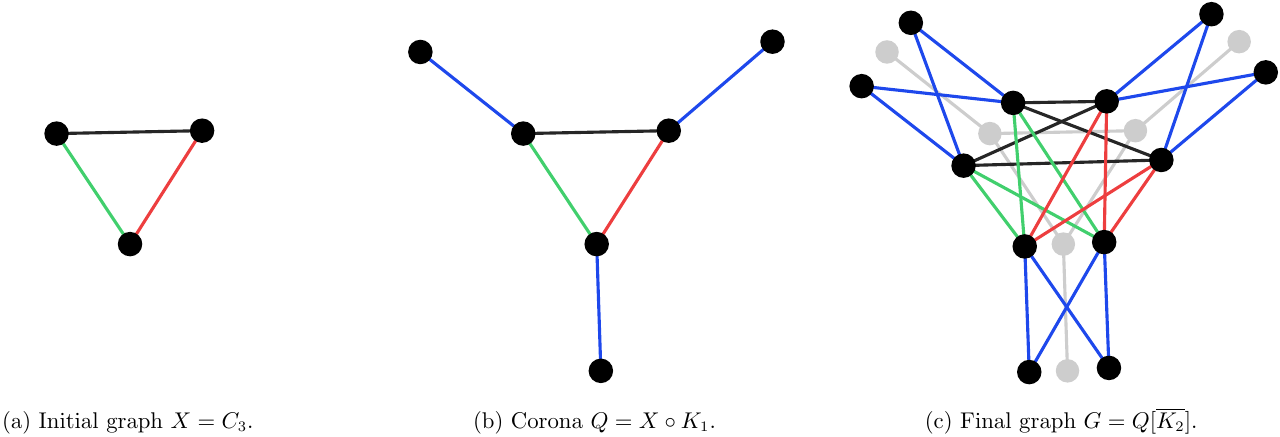}
    \caption{
    Construction of $G$. Every vertex of $Q$ is replaced by two nonadjacent vertices and every edge becomes a $K_{2,2}.$} 
    \label{fig:3-reduction-1}
\end{figure}

The lexicographic product $G[H]$ has vertex set
$V(G)\times V(H)$, where $(u,x)$ and $(v,y)$
are adjacent if $uv\in E(G)$, or if $u=v$
and $xy\in E(H)$.
The corona $G\circ H$ is obtained from $G$
by attaching to each vertex a disjoint copy
of $H$, joined completely to that vertex, see \Cref{fig:3-reduction-1} for an example.

\begin{lem}
\label{lem:corona-twin-connector}
Let $X$ be a connected $C_4$-free graph with
$\delta(X)\geq2$.  
Let $Q=X\circ K_1$ be the corona obtained by
adding a private leaf $v'$ adjacent to each $v\in V(X)$, and let $G=Q[\overline{K_2}]$.
Thus every vertex $u$ of $Q$ is replaced by two nonadjacent twins, and every edge of $Q$ is replaced by a copy of $K_{2,2}$.  
Then
\[
 G\in\NonPrimeMPF
 \quad\Longleftrightarrow\quad
 X\text{ has a fixed-point-free involutory automorphism}.
 \tag{4.3}\label{eq:connector-equivalence}
\]
Moreover, $G$ is connected and always factorable.  
If $X$ is bipartite, then $G$ is bipartite and Eulerian, and $\delta(G)=2$.
\end{lem}

\begin{proof}
Let $A=A_X$.  
With the vertices of $X$ preceding their private
leaves,
\[
 A_Q=\begin{pmatrix}A&I\\ I&0\end{pmatrix},
 \qquad
 A_Q^{-1}=\begin{pmatrix}0&I\\ I&-A\end{pmatrix}.
 \tag{4.4}\label{eq:corona-inverse}
\]
In particular, $A_Q$ is nonsingular.  
Next we set
\[
 J=\begin{pmatrix}1&1\\1&1\end{pmatrix},
 \qquad
 P=\begin{pmatrix}0&1\\1&0\end{pmatrix}.
\]
Then $A_G=A_Q\otimes J$ because every edge of $Q$ is replaced by $K_{2,2}$, and $G$ is always factorable because one can see that $(I\otimes P)(A_Q\otimes J)=A_Q\otimes J$.
Here one can see that $I\otimes P$ is a perfect matching and $A_Q\otimes J = A_G$ is an
adjacency matrix, so this is a valid factorization.

To prove the equivalence, suppose first that $X$ has a fixed-point-free involutory automorphism $p$.  
We first extend $p$ to $Q$ by $p(v')=p(v)'$, where $v'$ is the private leaf adjacent to $v$. 
Let $\Pi$ be the permutation matrix representing this extension of $p$.  
Since $p$ is fixed-point-free and considering the method of extension, $\Pi$ has zero diagonal.
It is also symmetric because $p$ is an involution. The matrix $\Pi$ commutes with $A_Q$.
We set $D=\Pi A_Q$, $\Delta=\diag(D)$, $D^\circ=D-\Delta$, and define $H=\Pi\otimes J$, and $K=D^\circ\otimes I_2+\Delta\otimes P$.
The matrix $D$ is a symmetric $0$-$1$ matrix, although it may have nonzero diagonal.  
We note that  $H=\Pi\otimes J$, and $K=D^\circ\otimes I_2+\Delta\otimes P$ replaces each such diagonal
entry by an edge joining the two corresponding twins. Hence $H$ and $K$ are adjacency matrices.  
We have $JP=PJ=J$ and since $\Pi$ is involutory, we have $\Pi D=D\Pi=A_Q$ which implies $HK=KH=A_Q\otimes J=A_G$.
Every vertex has $H$-degree two.  
The vertices over
$u\in V(Q)$, that is the two nonadjacent vertices replacing $u$ in $G$, have $K$-degree $d_Q(u)$.
In particular, vertices over the core $X$ have $K$-degree at least three because $\delta(X) \ge 2$ and a leaf is added to each vertex to create $Q$.  
Neither factor is a perfect matching, so $G$ is nonprime.

Conversely, suppose that $A_G=A_HA_K$ is a nonprime factorization.  
The factors commute with each other and with $A_G$.  By \eqref{eq:corona-inverse} and $A_Q$ being nonsingular,
\[
 \ker A_G
 =\mathbb R^{V(Q)}\otimes
   \operatorname{span}\{(1,-1)\}.
\]
Each symmetric factor preserves this kernel and its orthogonal complement.  
It therefore commutes with the permutation that
simultaneously exchanges the two twins in every twin class.

Consequently, every $2\times2$ block of $A_H$, indexed by two twin classes, has the form
\[
                       \begin{pmatrix}a&b\\b&a\end{pmatrix}.
\]
For a diagonal block $a=0$, and otherwise $a,b\in\{0,1\}$.  
Let $R$ be the matrix of block row sums $a+b$, and define $S$ analogously from $A_K$.  
The matrices $R,S$ are symmetric nonnegative integer matrices; their off-diagonal entries lie in $\{0,1,2\}$, and their diagonal entries lie in $\{0,1\}$.  

Let $x\in\mathbb R^{V(Q)}$, and define
$\widetilde{x}\in\mathbb R^{V(G)}$ by
$\widetilde{x}_{(u,i)}=x_u$ for $i\in\{1,2\}$.
Since every $2\times2$ block of $A_H$ and $A_K$
has constant row sum, we have $A_H\widetilde{x}=\widetilde{Rx}$,
$A_K\widetilde{x}=\widetilde{Sx}$.
Moreover, $A_G=A_Q\otimes J$ gives $A_G\widetilde{x}=\widetilde{2A_Qx}$.
Thus $A_HA_K=A_G$ implies $RS=2A_Q$.
Since $A_HA_K=A_KA_H$, we also obtain
$SR=2A_Q$.

The $H$-degree, respectively $K$-degree, of a vertex over $u$ is the row sum of row $u$ of $R$, respectively $S$.

Adding private leaves creates no cycle, so $Q$ remains
$C_4$-free.  
Next we fix a vertex $z\in V(G)$, and project its
$H$-neighbors and $K$-neighbors onto $V(Q)$.  
The two projected sets are disjoint, and every vertex of one is adjacent in $Q$ to every vertex of the
other.
Because an $H$-edge followed by a $K$-edge contributes thevcorresponding edge of $G$.  
In particular, a common projection would produce either a loop or an edge between the two nonadjacent twins of one class.  
Since $Q$ is $C_4$-free, one of the two projected sets has size one. 
This means at least one of the $H$-degree or the $K$-degree of a vertex is at most two.

Call a core vertex $u\in V(X)$ $H$-oriented if both
$(u,1)$ and $(u,2)$ have $H$-degree at most two.
Define $K$-oriented symmetrically.  
For every core vertex $u\in V(X)$ and $z\in\{(u,1),(u,2)\}$,
we have $d_H(z)d_K(z)=d_G(z)=2d_Q(u)\geq 6$.
Thus exactly one of the two orientations holds at every core vertex.

The orientation is constant on the connected graph $X$.  To see this, first suppose that $u$ is $H$-oriented.  
Then $d_K(z)\geq 3$ for each $z\in\{(u,1),(u,2)\}$.
Because one $2\times2$ block contributes at most two neighbors,
the projected $K$-neighborhood has size at least two.
The two projected neighborhoods are disjoint and completely
adjacent in $Q$. Since $Q$ is $C_4$-free and the projected
$K$-neighborhood has size at least two, the nonempty projected
$H$-neighborhood of $z$ must be a singleton, say $\{w\}$.

Since $K$-degree is constant along $H$-edges,
every $H$-neighbor $(w,j)$ of $z$ satisfies
$d_K((w,j))=d_K(z)\geq 3$.
Thus $w\in V(X)$, since the two vertices replacing
a private leaf have degree two in $G$.
Moreover, $w$ is $H$-oriented, because $d_K((w,j))\geq 3$ implies $d_H((w,j))\leq 2$, and the two vertices $(w,1)$ and $(w,2)$ have the same $H$-degree.

Now let $v\in V(X)$ be adjacent to $u$ in $X$.
For any $i,k\in\{1,2\}$, the vertices
$(u,i)$ and $(v,k)$ are adjacent in $G$.
Since $A_G=A_HA_K$, there is an
$H$-edge followed by a $K$-edge joining them.
By the choice of $w$, the middle vertex
must be $(w,j)$ for some $j\in\{1,2\}$.
Since $H$-degree is constant along $K$-edges,
we obtain $d_H((v,k))=d_H((w,j))\leq 2$.
Hence $v$ is also $H$-oriented.
Since $X$ is connected, the orientation
is constant on $V(X)$.

Exchange the factors if necessary and assume that every core vertex is $H$-oriented. 
Order $V(Q)$ as the core followed by the corresponding leaves.  
Every core row of $R$ has exactly one nonzero entry, and that entry lies in a core column.  
By symmetry, we have
\[
 R=\begin{pmatrix}R_0&0\\0&R_1\end{pmatrix},
 \tag{4.9}\label{eq:R-blocks}
\]
where every row of $R_0$ has exactly one nonzero entry.
$RS=SR=2A_Q$ and the nonsingularity of $A_Q$
imply that $R$ and $S$ are nonsingular.  Writing
\[ S=\begin{pmatrix}S_{00}&S_{01}\\S_{10}&S_{11}\end{pmatrix}
\]
and comparing blocks in $RS=2A_Q$ gives
\[
 R_0S_{00}=2A,\quad R_0S_{01}=2I,\quad
 R_1S_{10}=2I,\quad R_1S_{11}=0.
 \tag{4.10}\label{eq:block-comparison}
\]
Thus $S_{11}=0$ because $R_1$ is nonsingular.  
Since $R_0,R_1,S$ are symmetric, $S_{10}=S_{01}^{\mathsf T}$ implies that  $2R_1^{-1}=2R_0^{-1}$, and hence $R_1=R_0$.

Since \(R_0\) is symmetric and every row has exactly one nonzero entry, its support defines a permutation \(p\) of \(V(X)\) satisfying \(p^2=\mathrm{id}\).
We next write $\rho_u=(R_0)_{u,p(u)}>0$.
Then $\rho_{p(u)}=\rho_u$.  
From the first equation in \eqref{eq:block-comparison}, $\rho_u(S_{00})_{p(u),v}=2A_{uv}$.
Using the symmetry of $S_{00}$ yields
\[
 \frac{A_{uv}}{\rho_u}
 =
 \frac{A_{p(u),p(v)}}{\rho_v}.
 \tag{4.11}\label{eq:weight-propagation}
\]
Thus $p$ preserves adjacency, and
$\rho_u=\rho_v$ whenever $uv\in E(X)$.  Since $X$ is connected, $p\in\Aut(X)$ and all weights have a common value $\rho\in\{1,2\}$.

If $\rho=1$, then every row of
$R=\diag(R_0,R_0)$ has sum one, if $\rho=1$, then every row of $R=\diag(R_0,R_0)$ has sum one, so $H$ is a
perfect matching.
This contradicts our choice of a factorization in which neither factor is a perfect matching.
Hence $\rho=2$.
Hence we have $\rho=2$.  
A diagonal entry of $R_0$ lies in $\{0,1\}$, so it cannot equal two, so $p$ has no fixed point.  Therefore $p$ is a fixed-point-free involutory automorphism of $X$, proving
\eqref{eq:connector-equivalence}.

The remaining structural properties follow directly from the construction.  

In particular, for every $u\in V(Q)$ and $i\in\{1,2\}$,
we have $d_G((u,i))=2d_Q(u)$.
Thus all degrees in $G$ are even, and both vertices
$(u,1)$ and $(u,2)$ have degree two whenever
$u$ is a private leaf of $Q$.
\end{proof}

\begin{thm}[]
\label{thm:connected-prime}
$\NonPrimeMPF$ is $\NP$-complete on connected graphs, and
$\PrimeMPF$ is $\coNP$-complete on connected graphs.  Hardness holds even for connected bipartite Eulerian graphs of minimum degree two that are assumed to be factorable, with a factorization supplied
as part of the assumption.
\end{thm}

\begin{proof}
Membership in $\NP$ and $\coNP$, respectively, is unchanged.
Given an instance $U$ of $\FPFInv$, perform the connected
preprocessing in \eqref{eq:connected-preprocess} and construct
$X=L(Y)$ as in \Cref{thm:exact-npc}; for inputs of order less than
three, use the corresponding fixed graph $L(C_4)$ or $L(P_3)$
specified above.  Thus $X$ is connected, bipartite,
$C_4$-free, has minimum degree two, and 
\[
 U\in\FPFInv
 \quad\Longleftrightarrow\quad
 X\in\FPFInv.
\]
Construct $G=(X\circ K_1)[\overline{K_2}]$.  By
\Cref{lem:corona-twin-connector}, one can see that 
\[
 U\in\FPFInv
 \quad\Longleftrightarrow\quad
 G\in\NonPrimeMPF.
\]
The construction takes polynomial timeand every output has all the stated
properties.  In particular,
$(I\otimes P)(A_Q\otimes J)=A_Q\otimes J$ supplies a factorization on both positive and negative instances.  This proves the first claim;
complementing the equivalence proves the second.
\end{proof}

\begin{cor}
\label{cor:strict-prime}
The problem $\StrictPrimeMPF$ belongs to $\DP$ and is both
$\NP$-hard and $\coNP$-hard under polynomial-time reductions.
\end{cor}

\begin{proof}
We have $\ExactMPF\in\NP$ and
$\PrimeMPF\in\coNP$.  Therefore
\[
                  \StrictPrimeMPF
                  =\ExactMPF\cap\PrimeMPF
                  \in\DP.
\]

For $\NP$-hardness, we use the connected outputs $X$ from \Cref{thm:exact-npc}.  
Each such $X$ is prime by \Cref{cor:connected-c4-prime}, so it is strictly prime if and only if
it is factorable.

For $\coNP$-hardness, reduce from
$\overline{\FPFInv}$.  
Given an instance $U$, apply the connected
preprocessing in \eqref{eq:connected-preprocess}, put $X=L(Y)$, and form the doubled graph $Z=X\sqcup X$ from \Cref{thm:nonprime-npc}.
For $|V(U)|<3$, use the corresponding fixed
graph $X=L(C_4)$ or $X=L(P_3)$ specified above.  The graph $Z$ is always factorable, and
\Cref{lem:reduction-equivalence} together with
\eqref{eq:double-equivalence} gives
\[
\begin{aligned}
 U\notin\FPFInv
 &\quad\Longleftrightarrow\quad X\notin\ExactMPF\\
 &\quad\Longleftrightarrow\quad Z\in\PrimeMPF
 \quad\Longleftrightarrow\quad Z\in\StrictPrimeMPF .
\end{aligned}
\]
The construction takes polynomial time, and $\overline{\FPFInv}$ is $\coNP$-complete.
\end{proof}


\section{Random Graphs}\label{sec:random}
In this section, we study the probability that a random graph admits a
matrix product factorization. We use the Erd\H{o}s--R\'enyi model
$G(n,p)$: the vertex set is $[n]=\{1,\ldots,n\}$, and each unordered
pair of distinct vertices forms an edge independently with probability
$p=p(n)\in[0,1]$. All asymptotic statements are understood as
$n\to\infty$. An event occurs with high probability if its probability
tends to one.

We first use the fact that every factorable graph has an even number
of edges to obtain a general upper bound on the probability of
factorability and a necessary condition for factorability with high
probability. We then determine this probability up to an additive
$o(1)$ term in the sparse range $p=o(n^{-4/3})$. In this range, with
high probability, every connected component is isomorphic to $K_1$,
$K_2$, or $P_3$. Factorability therefore reduces to parity conditions
on the numbers of these components, which we analyze by exposing
the edges one at a time.
\begin{lem}{\rm (\cite[Theorem 4]{PrasadSudhakaraSujathaVinay2013}, see also \cite[Theorem 3.3]{MaghsoudiMiraftabSuda2025})}\label{lem:mpf_even}
 If $G$ is an MPF graph, then $G$ has an even number of edges
\end{lem}

\begin{lem}
Let $G\sim G(n,p)$ and $N=\binom{n}{2}$. Then
\[
\Pr(G\text{ has an MPF})
\le \frac{1+(1-2p)^N}{2}.
\]
\end{lem}

\begin{proof}
Let $M=|E(G)|$. Since $M\sim\operatorname{Bin}(N,p)$, we have the following:
\begin{align*}
\mathbb{E}[(-1)^M]&=\Pr(\textit{M is even}) -\Pr(\textit{ M is odd})\\
&=\sum_{k=0}^{N}(-1)^k\binom Nk p^k(1-p)^{N-k}=(1-2p)^N.
\end{align*}
Moreover, one can see that
\[
\mathbf{1}_{\{M\text{ is even}\}}
=\frac{1+(-1)^M}{2}.
\]
Taking expectations gives $\mathbb E(\mathbf{1}_{\{M\text{ is even}\}})= 1. \Pr(M\text{ is even})+0.\Pr(M\text{ is odd})$ and thus we obtain
\[
\Pr(M\text{ is even})
=\frac{1+(1-2p)^N}{2}.
\]
If $G$ has an MPF, then it follows from \Cref{lem:mpf_even} that $M$ is even. 
Consequently, we have
\[
\Pr(G\text{ has an MPF})
\le \Pr(M\text{ is even})
=\frac{1+(1-2p)^N}{2}.\qedhere
\]
\end{proof}

\begin{cor}
If $G\sim G(n,p)$ admits an MPF with probability tending
to one, then
\[
\min\{p,1-p\}=o(n^{-2}).
\]
\end{cor}

\begin{proof}
By the preceding lemma, if $\Pr(G\text{ has an MPF})\to1$, then we have $(1-2p)^N\to1$.
On the other hand,
\[
|1-2p|^N
\le \exp\bigl(-2N\min\{p,1-p\}\bigr).
\]
Thus we obtain $N\min\{p,1-p\}\to 0$.
Since $N=\binom n2=\Theta(n^2)$, the result follows.
\end{proof}

\begin{defn}
A graph is called \defin {small linear forest} if every connected component of $G$ is isomorphic
to $K_1$, $K_2$, or $P_3$.
\end{defn}

\begin{lem}\label{lem:small-forest-mpf}
Let $G$ be a small linear forest.
Then $G$ admits an MPF if
and only if the numbers of $K_2$-components and
$P_3$-components are both even.
\end{lem}

\begin{proof}
Suppose first that $A(G)=A(H)A(K)$.
By \Cref{lem:basic-product}(3), we already know that  $d_G(u)=d_H(u)d_K(u)$ for every vertex $u$. 
Since $\Delta(G)\le2$, every vertex of degree two
in $G$ has one of the two types
\[
(d_H(u),d_K(u))=(1,2)
\quad\text{or}\quad
(2,1).
\]

We show that every vertex of type $(1,2)$ has a unique
neighbor in $H$, which is also of type $(1,2)$.
Let $u$ be such a vertex, and let $v$ be its unique
neighbor in $H$.
It follows from \Cref{lem:basic-product} that
$d_K(v)=d_K(u)=2$, see \Cref{fig:u=v}.
\begin{figure}[H]
    \centering
    \includegraphics[scale=0.8]{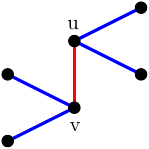}
    \caption{The edge $uv$}
    \label{fig:u=v}
\end{figure}
Since $uv\in E(H)$ and $d_H(v)d_K(v)=d_G(v)\le2$,
we obtain $d_H(v)=1$. 
Thus $v$ also has type $(1,2)$.

Therefore, $H$ pairs all vertices of type $(1,2)$,
so their number is even. 
Similarly, $K$ pairs
the vertices of type $(2,1)$, and their number is
also even.
Consequently, the number of degree-two vertices
of $G$ is even. Since each $P_3$-component contains
exactly one degree-two vertex, the number of
$P_3$-components is even.
Furthermore, $G$ has an even number of edges,
as shown above. Since
\[
|E(G)|
=\#\{K_2\text{-components}\}
+2\#\{P_3\text{-components}\},
\]
the number of $K_2$-components is also even.

Conversely, suppose both numbers are even.
Pair the $K_2$-components and, separately, the
$P_3$-components.

For each pair of isomorphic components, let
$T$ be the adjacency matrix of $K_2$ or $P_3$,
as appropriate. Then
\[
\begin{pmatrix}
T&0\\
0&T
\end{pmatrix}
=
\begin{pmatrix}
0&I\\
I&0
\end{pmatrix}
\begin{pmatrix}
0&T\\
T&0
\end{pmatrix}.
\]
Both factors on the right are adjacency matrices
of simple graphs. Taking their block-diagonal
direct sums over all pairs, and using zero blocks
for isolated vertices, gives an MPF of $G$.
\end{proof}

\begin{lem}\label{lem:small-forest-whp}
Let $G\sim G(n,p)$. If $p=o(n^{-4/3})$, then
with high probability $G$ is a small linear forest.
\end{lem}

\begin{proof}
Since $p=o(n^{-4/3})$, we have
$n^4p^3=o(1)$.
Every connected graph on at least four vertices
contains a tree on four vertices as a subgraph.
There are exactly two isomorphism types of such
trees, namely $P_4$ and $K_{1,3}$, and there are
$16$ labeled trees on a fixed set of four vertices.
Let $X_4$ count copies of four-vertex trees in $G$.
Then we have
\[
\mathbb{E}[X_4]
=16\binom n4p^3
\le\frac23n^4p^3
=o(1).
\]

Next, let $X_3$ count triangles in $G$. We have
\[
\mathbb{E}[X_3]
=\binom n3p^3
=O(n^3p^3)
=o(1).
\]

By Markov's inequality, one can see that 
$\Pr(X_4+X_3>0)
\le \mathbb{E}[X_4]+\mathbb{E}[X_3]
=o(1)$.

Thus, with high probability, $G$ contains neither
a tree on four vertices nor a triangle.
Consequently, every connected component has at
most three vertices, and each three-vertex
component is a copy of $P_3$. Hence all components
are isomorphic to $K_1$, $K_2$, or $P_3$.
\end{proof}

A \defin{wedge} is a pair of distinct
edges sharing a common endpoint. 
Equivalently, it consists of a vertex $v$ and two distinct
neighbors of $v$. We call $v$ the center of
the wedge.

\begin{thm}\label{main_2}
Let $G\sim G(n,p)$, where $p=o(n^{-4/3})$, and put
$N=\binom{n}{2}$ and $\lambda=n\binom{n-1}{2}p^2$.
Then
\[
\Pr(G\text{ is MPF})
=\frac{[1+(1-2p)^N][1+e^{-2\lambda}]}{4}+o(1).
\]
\end{thm}

\begin{proof}
Let
\[
W=\sum_{v\in V(G)}\binom{d_G(v)}{2}
\]
be the number of wedges in $G$.
By \Cref{lem:small-forest-whp}, $G$ is a small
linear forest with probability $1-o(1)$.
On this event, let $r_2$ and $r_3$ denote the
numbers of $K_2$-components and
$P_3$-components, respectively. Then
we have $|E(G)|=r_2+2r_3$, and $W=r_3$.
By \Cref{lem:small-forest-mpf}, $G$ is MPF
if and only if $r_2$ and $r_3$ are both even.
Equivalently, $|E(G)|$ and $W$ are both even.

Since these two events coincide whenever $G$ is a
small linear forest, and this occurs with probability
$1-o(1)$ by \Cref{lem:small-forest-whp}, we obtain
\begin{equation}\label{eq:42-parity}
\Pr(G\text{ is MPF})
=\Pr(|E(G)|\text{ even},\,W\text{ even})+o(1).
\end{equation}
We first show that, uniformly for $m\le n/16$,
\begin{equation}\label{eq:42-fixed-m}
\mathbb E[(-1)^W\mid |E(G)|=m]
=e^{-4m(m-1)/n}
+O\left(\frac{m^3}{n^2}+\frac mn\right).
\end{equation}

Given that $G$ has exactly $m$ edges, every set of
$m$ edges is equally likely. We may therefore generate
$G$ by selecting $m$ edges uniformly at random, one at
a time and without replacement, from the $N$ possible
edges. Let $e_1,\ldots,e_m$ denote the selected edges
in order. For $0\le j\le m$, let $G_j$ be the graph
with edge set $\{e_1,\ldots,e_j\}$, and put $W_j=W(G_j)$.
Suppose that $e_j=uv$. Adding $uv$ creates
exactly $d_{G_{j-1}}(u)+d_{G_{j-1}}(v)$
new wedges. Hence
\[
W_j-W_{j-1}
=d_{G_{j-1}}(u)+d_{G_{j-1}}(v).
\]
In particular, $W_j-W_{j-1}$ is odd precisely
when $u$ and $v$ have degrees of opposite
parity in $G_{j-1}$.
Let $o_j$ be the number of odd-degree vertices
of $G_{j-1}$. 
\begin{clm}\label{clm:bound}
For every $j$, we have $2(j-1)-2W_{j-1}\le o_j\le 2(j-1)$.
\end{clm}
\begin{clmproof}
Since $d-\mathbf 1_{\{d\text{ odd}\}}(d)\le d(d-1)$,
for every nonnegative integer $d$, summing
over the vertices of $G_{j-1}$ gives
\begin{align*}
\sum_v \deg(v)-\sum_v{\bf{1}}_{d \textit{ odd}}(\deg (v))
\le & \sum_v \deg(v)(\deg(v)-1).\\
2(j-1) -o_j\le & \sum_{v\in V(G_{j-1})}2\binom{\deg(v)}2\\
2(j-1) -o_j\le & 2W_{j-1}
\end{align*}
Every odd-degree vertex has degree at least one and so $o_j\le\sum_vd(v)$, which implies that $o_j\leq 2(j-1)$. Thus the claim is proved.
\end{clmproof}
Next we claim the following:
\begin{clm}\label{clm:oj(n-oj)}
For every $j$, we have $0\le 2(j-1)n-o_j(n-o_j)
\le 2nW_{j-1}+4(j-1)^2$.
\end{clm}
\begin{clmproof}
It follows from \Cref{clm:bound} that we obtain $2(j-1)-o_j\le 2W_{j-1}$ and so we have $0\le n\bigl(2(j-1)-o_j\bigr)
\le 2nW_{j-1}$.
Next we consider $\bigl|o_j(n-o_j)-2(j-1)n\bigr|$ which can be written as 
$\bigl|no_j-o_j^2-2(j-1)n\bigr|$.
We now collect the terms containing $n$, and obtain $\bigl|n(o_j-2(j-1))-o_j^2\bigr|=\bigl|-n(2(j-1)-o_j)-o_j^2\bigr|$.
Since $n(2(j-1)-o_j)\ge0$, and $o_j^2\ge0$, we infer that the quantity inside the absolute value is nonpositive. 
Removing the absolute value changes its sign, giving
$\bigl|o_j(n-o_j)-2(j-1)n\bigr|=n(2(j-1)-o_j)+o_j^2$.
On the hand we always have $0\le o_j\le 2(j-1)$, which gives us $o_j^2\le 4(j-1)^2$.
In addition, we already proved that $0\le n\bigl(2(j-1)-o_j\bigr)
\le 2nW_{j-1}$ which proves the cliam.
\end{clmproof}

In the next claim we prove that 

\begin{clm}\label{clm:odd-increment}
Uniformly for $1\le j\le n/16$, we have
$$\Pr(W_j-W_{j-1}\text{ odd}\mid G_{j-1})=\frac{4(j-1)}n
+O\left(
\frac{W_{j-1}+1}{n}+\frac{j^2}{n^2}
\right)$$
\end{clm}

\begin{clmproof}
We previously established that $W_j-W_{j-1}=d_{G_{j-1}}(u)+d_{G_{j-1}}(v)$.
Therefore, $W_j-W_{j-1}$ is odd if and only if the new edge $uv$ joins an odd-degree vertex to an even-degree vertex of $G_{j-1}$.
The number of unordered pairs with endpoints of opposite degree parity is exactly $o_j(n-o_j)$.
But we note that not every pair counted by $o_j(n-o_j)$ is available for choosing the next edge $e_j$ to add to $G_{j-1}$.
Let $T_j$ denote the number of existing edges of $G_{j-1}$ that join vertices of opposite degree parity and so $0\le T_j\le j-1$
Thus the number of available nonedges joining vertices of opposite degree parity is exactly $o_j(n-o_j)-T_j$.
Conditioned on $G_{j-1}$, every available nonedge has the same probability $1/(N-(j-1))$ of being selected next, where $N=\binom{n}{2}$.
Thus we obtain $$\Pr(W_j-W_{j-1}\text{ odd}\mid G_{j-1})=\frac{o_j(n-o_j)-T_j}{N-(j-1)}.$$
By \Cref{clm:oj(n-oj)} and $0\le T_j\le j-1$, we have
\[
0\le 2(j-1)n-\bigl(o_j(n-o_j)-T_j\bigr)
\le 2nW_{j-1}+4(j-1)^2+(j-1).
\]
Therefore, we obtain $o_j(n-o_j)-T_j
=2(j-1)n+O\bigl(nW_{j-1}+j^2+j\bigr)$.
Since $j\le n/16$, we have $j-1\le n/16$. Therefore, for $n\ge16$, we have
\[
N-(j-1)\ge\frac{n(n-1)}2-\frac n{16}
=\frac{n^2}{2}-\frac{9n}{16}\ge\frac{n^2}{4}.
\]
Dividing by $N-(j-1)$, we obtain
\[
\frac{o_j(n-o_j)-T_j}{N-(j-1)}
=
\frac{2(j-1)n}{N-(j-1)}
+
O\left(\frac{W_{j-1}}n+\frac{j^2+j}{n^2}\right).
\]
Moreover, since $2N=n(n-1)$, we have
\[
\begin{aligned}
0
&\le
\frac{2(j-1)n}{N-(j-1)}-\frac{4(j-1)}n=
\frac{2(j-1)\bigl(n+2(j-1)\bigr)}
     {n\bigl(N-(j-1)\bigr)}
\le \frac{9}{16n},
\end{aligned}
\]
where the last inequality uses $j-1\le n/16$ and
$N-(j-1)\ge n^2/4$.
Combining this with the preceding estimate and
$j/n^2\le 1/(16n)$ gives
\[
\Pr(W_j-W_{j-1}\text{ odd}\mid G_{j-1})
=
\frac{4(j-1)}n+
O\left(
\frac{W_{j-1}+1}{n}+\frac{j^2}{n^2}
\right).
\]
This proves the claim.
\end{clmproof}

Since $G_{j-1}$ is uniformly distributed
among graphs with $j-1$ edges.
If $F$ is any specified set of $j-1$ edges, then
\[
\Pr(E(G_{j-1})=F)=\frac1{\binom N{j-1}}.
\]
So one can see that 
\begin{equation}\label{eqi:wj-1}
\mathbb E[W_{j-1}]
=n\binom{n-1}{2}
\frac{(j-1)(j-2)}{N(N-1)}
=O\left(\frac{j^2}{n}\right).
\end{equation}
\begin{clm}\label{clm:5:11}
Assume that $\pi_j=\frac{4(j-1)}n$. Then we have 
\[
\mathbb E[(-1)^{W_j}]=(1-2\pi_j)\mathbb E[(-1)^{W_{j-1}}]
+O\left(\frac{j^2}{n^2}+\frac1n\right).
\]
\end{clm}

\begin{clmproof}
Our strategy is to use the equality $(-1)^{W_j}=(-1)^{W_{j-1}}(-1)^{W_j-W_{j-1}}$.
More precisely we have $\mathbb E[(-1)^{W_j}]=\mathbb E[(-1)^{W_{j-1}}(-1)^{W_j-W_{j-1}}]$.
By the law of total expectation, we infer that 
\[
\begin{aligned}
\mathbb E[(-1)^{W_j}]
&=\mathbb E\Big[
\mathbb E[
(-1)^{W_{j-1}}
(-1)^{W_j-W_{j-1}}
\mid G_{j-1}]
\Big].
\end{aligned}
\]
Since $W_{j-1}$ is determined by $G_{j-1}$, the quantity $(-1)^{W_{j-1}}$ is fixed when we condition on $G_{j-1}$.
We can therefore take it outside the inner conditional expectation:
\[
\begin{aligned}
\mathbb E[(-1)^{W_j}]
&=\mathbb E\Big[
(-1)^{W_{j-1}}
\mathbb E[
(-1)^{W_j-W_{j-1}}
\mid G_{j-1}]
\Big].
\end{aligned}
\]
Consider the random variable
$X=(-1)^{W_j-W_{j-1}}$.
If $W_j-W_{j-1}$ is even, then $X=1$.
Otherwise $W_j-W_{j-1}$ is odd, then $X=-1$.
The probability $\Pr(X=-1\mid G_{j-1})$
is estimated in \Cref{clm:odd-increment}.
Let $\Pr(X=-1\mid G_{j-1})=q_j$.
Thus, conditioned on $G_{j-1}$,
\[
\begin{aligned}
\mathbb E[X\mid G_{j-1}]
&=1\cdot\Pr(X=1\mid G_{j-1})+(-1)\cdot\Pr(X=-1\mid G_{j-1})\\
&=1-2q_j.
\end{aligned}
\]
So we obtained 
\[
\begin{aligned}
\mathbb E[(-1)^{W_j}]
&=\mathbb E\Big[
(-1)^{W_{j-1}}(1-2q_j)]
\Big].
\end{aligned}
\]
By \Cref{clm:odd-increment}, we have, uniformly for $j\le n/16$,
\[
q_j=\pi_j+
O\left(
\frac{W_{j-1}+1}{n}+\frac{j^2}{n^2}
\right).
\]
Since $\pi_j$ is deterministic, we can write
\begin{align*}
\mathbb E[(-1)^{W_j}]
&=\mathbb E\left[
(-1)^{W_{j-1}}
\bigl((1-2\pi_j)-2(q_j-\pi_j)\bigr)
\right]\\
&=(1-2\pi_j)\mathbb E[(-1)^{W_{j-1}}]-2\mathbb E\left[
(-1)^{W_{j-1}}(q_j-\pi_j)
\right].
\end{align*}
By the triangle inequality and
$|(-1)^{W_{j-1}}|=1$, we obtain
\begin{align*}
&\left|
\mathbb E\left[
(-1)^{W_{j-1}}(q_j-\pi_j)
\right]\right|\le \mathbb E[|q_j-\pi_j|]=O\left(
\frac{\mathbb E[W_{j-1}]+1}{n}
+\frac{j^2}{n^2}
\right).
\end{align*}
It follows from \Cref{eqi:wj-1} that $\mathbb E[W_{j-1}]
=O\left(\frac{j^2}{n}\right)$ which implies $\mathbb E[|q_j-\pi_j|]
=O\left(\frac{j^2}{n^2}+\frac1n\right)$.
Combining these estimates proves the claim.
\end{clmproof}

\begin{clm}
$$\mathbb E[(-1)^{W_m}]
=\prod_{j=1}^m(1-2\pi_j)
+O\left(\frac{m^3}{n^2}+\frac mn\right).
$$
\end{clm}

\begin{clmproof}
Write $\beta_j=\mathbb E[(-1)^{W_j}]$, so $\beta_0=1$. By \Cref{clm:5:11}, there is a constant
$C>0$, independent of $j$, such that for $1\le j\le n/16$,
\[
\beta_j=(1-2\pi_j)\,\beta_{j-1}+e_j,
\qquad
|e_j|\le C\left(\frac{j^2}{n^2}+\frac1n\right).
\]
For $1\le j\le n/16$ we have $0\le \pi_j=\frac{4(j-1)}{n}\le \frac14$, hence
$0\le 1-2\pi_j\le 1$.

Fix $m\le n/16$. Let $P_0=1$ and $P_j=\prod_{i=1}^{j}(1-2\pi_i)$, and set $d_j=\beta_j-P_j$.
Then $d_0=0$. Since $P_j=(1-2\pi_j)P_{j-1}$, subtracting this from the recurrence for $\beta_j$ gives $d_j=(1-2\pi_j)\,d_{j-1}+e_j$.
Because $0\le 1-2\pi_j\le 1$, it follows that $|d_j|\le |d_{j-1}|+|e_j|$.
Summing over $j=1,\dots,m$, the left side telescopes. Using $d_0=0$ and $\sum_{j=1}^m j^2\le m^3$, we have
\[
|d_m|\le \sum_{j=1}^m |e_j|
\le C\sum_{j=1}^m\left(\frac{j^2}{n^2}+\frac1n\right)
\le C\left(\frac{m^3}{n^2}+\frac mn\right).\qedhere
\]
\end{clmproof}

\begin{clm}\label{clm:diff}
For every integer $0\le m\le n/16$ with
$\Pr(|E(G)|=m)>0$, we have
\[
\mathbb E[(-1)^W\mid |E(G)|=m]
=e^{-4m(m-1)/n}
+O\left(\frac{m^3}{n^2}+\frac mn\right),
\]
where the error bound is uniform in $m$.
\end{clm}

\begin{clmproof}
Recall that $\pi_j=4(j-1)/n$ and put
$P_m=\prod_{j=1}^m(1-2\pi_j)$, with $P_0=1$.
Since $j\le m\le n/16$, we have
$0\le2\pi_j\le1/2$. Using
$\log(1-x)=-x+O(x^2)$ uniformly for
$0\le x\le1/2$, we obtain
\[
\begin{aligned}
\log P_m
&=-2\sum_{j=1}^m\pi_j
  +O\left(\sum_{j=1}^m\pi_j^2\right)\\
&=-\frac8n\sum_{j=1}^m(j-1)
  +O\left(\frac1{n^2}\sum_{j=1}^m(j-1)^2\right)\\
&=-\frac{4m(m-1)}n
  +O\left(\frac{m^3}{n^2}\right).
\end{aligned}
\]
This calculation also holds for $m=0$, with empty sums equal to zero.
Both $\log P_m$ and $-4m(m-1)/n$ are nonpositive.
Since $|e^a-e^b|\le|a-b|$ for $a,b\le0$, it follows that
\[
P_m=e^{-4m(m-1)/n}
+O\left(\frac{m^3}{n^2}\right).
\]

The preceding product estimate concerns the fixed-edge
sampling process and gives
\[
\mathbb E[(-1)^{W_m}]
=P_m+O\left(\frac{m^3}{n^2}+\frac mn\right).
\]
Substituting the estimate for $P_m$, we obtain
\[
\begin{aligned}
\mathbb E[(-1)^{W_m}]
&=e^{-4m(m-1)/n}
  +O\left(\frac{m^3}{n^2}\right)
  +O\left(\frac{m^3}{n^2}+\frac mn\right)\\
&=e^{-4m(m-1)/n}
  +O\left(\frac{m^3}{n^2}+\frac mn\right).
\end{aligned}
\]

Finally, $G_m$ is uniformly distributed among graphs with
exactly $m$ edges. The original graph $G\sim G(n,p)$,
given $|E(G)|=m$, has this same distribution.
Since $W_m$ and $W$ count the wedges in these respective
graphs, we have $\mathbb E[(-1)^{W_m}]
=\mathbb E[(-1)^W\mid |E(G)|=m]$.
\end{clmproof}
Consequently, we obtain
\[
\mathbb E[(-1)^W\mid |E(G)|=m]
=e^{-4m(m-1)/n}
+O\left(\frac{m^3}{n^2}+\frac mn\right).
\]
This proves \eqref{eq:42-fixed-m}.
We now return to the original random graph $G\sim G(n,p)$.
Put $M=|E(G)|$ and $\mu=Np$.\footnote{all expectations in the remainder of the proof refer to this original model.}
Since $p=o(n^{-4/3})$, we have $\mu=o(n^{2/3})$.
As $M\sim\operatorname{Bin}(N,p)$,
Markov's inequality gives
\[
\Pr(|E(G)|>n/16)\le\frac{16\mu}{n}=o(1).
\]
Next we use the identity
$M^3=M(M-1)(M-2)+3M(M-1)+M$ and we obtain the following:
\begin{equation}\label{equ:m3}
\mathbb E[M^3]=N(N-1)(N-2)p^3+3N(N-1)p^2+Np\le \mu^3+3\mu^2+\mu=O(\mu^3+\mu),
\end{equation}

where the last equality follows from $\mu^2\le\mu+\mu^3$ for every $\mu\ge0$.
On the other hand, we have $\mathbb E[(-1)^W\mid M=m]=\Pr(W\text{ even}\mid M=m)-\Pr(W\text{ odd}\mid M=m)$.
Since both probabilities belong to $[0,1]$, we infer that $-1\le\mathbb E[(-1)^W\mid M=m]\le1$.
Next we apply the triangle inequality:
\begin{equation}\label{equ:upper_bould}
\left|
\mathbb E[(-1)^W\mid M=m]
-e^{-4m(m-1)/n}
\right|\le
\left|\mathbb E[(-1)^W\mid M=m]\right|
+e^{-4m(m-1)/n}\le1+1=2.
\end{equation}

We are going to apply \eqref{eq:42-fixed-m} on the event $M\le n/16$ and this bound on its complement. 
\begin{clm}
$\mathbb E\left|
\mathbb E[(-1)^W\mid M]-e^{-4M(M-1)/n}
\right|=o(1).$
\end{clm}
\begin{clmproof}
We first define $D(m)=\left|
\mathbb E[(-1)^W\mid M=m]
-e^{-4m(m-1)/n}
\right|$.
Then one can see that $\mathbb E[D(M)]
=\sum_{m=0}^N D(m)\Pr(M=m)$.
We split this sum according to whether $m\le n/16$:
\[
\begin{aligned}
\mathbb E[D(M)]
&=\sum_{m\le n/16}D(m)\Pr(M=m)+\sum_{m>n/16}D(m)\Pr(M=m).
\end{aligned}
\]
For every $m\le n/16$, it follows from \Cref{clm:diff} that
$D(m)\le C\left(\frac{m^3}{n^2}+\frac mn\right)$, where $C>0$ is independent of $m$ and $n$.
Therefore,
\[
\begin{aligned}
&\sum_{m\le n/16}D(m)\Pr(M=m)\le C\sum_{m\le n/16}
\left(\frac{m^3}{n^2}+\frac mn\right)\Pr(M=m)\le C\left(\frac{\mathbb E[M^3]}{n^2}
+\frac{\mathbb E[M]}n\right).
\end{aligned}
\]
For $m>n/16$, we cannot apply $\eqref{eq:42-fixed-m}$.
By \Cref{equ:upper_bould}, we have $D(m)\le 2$ for every $m$.

Consequently, we have 
\[
\begin{aligned}
\sum_{m>n/16}D(m)\Pr(M=m)
&\le2\sum_{m>n/16}\Pr(M=m)=2\Pr(M>n/16).
\end{aligned}
\]
Recall that we have already proved $\mathbb E[M]=\mu$, $\mathbb E[M^3]=O(\mu^3+\mu)$, see \Cref{equ:m3}.
Also again by Markov's inequality, we get
\[
\Pr(M>n/16)\le\frac{16\mu}{n}.
\]

Substituting these three estimates gives
\[
\begin{aligned}
\mathbb E[D(M)]
&\le C\left(
O\left(\frac{\mu^3+\mu}{n^2}\right)
+\frac{\mu}{n}
\right)+\frac{32\mu}{n}=O\left(
\frac{\mu^3+\mu}{n^2}
+\frac{\mu}{n}
\right).
\end{aligned}
\]

Finally, since $p=o(n^{-4/3})$ and $\mu=\binom n2p$, we have $\mu=o(n^{2/3})$ which proves the claim.
\end{clmproof}

We next replace the random exponent $4|E(G)|(|E(G)|-1)/n$ by the deterministic quantity $2\lambda$, where $\lambda=n\binom{n-1}{2}p^2$.
By the definitions of $\mu$ and $\lambda$,
\begin{equation}\label{equ:lambda}
\frac{4\mu^2}{n}-2\lambda
=n(n-1)p^2.  
\end{equation}

\begin{clm}\label{clm:mm-1}
$\mathbb E[|M(M-1)-\mu^2|]=O(\mu^{3/2}+\mu).$
\end{clm}
\begin{clmproof}
One can see that 
$M(M-1)-\mu^2=(M-\mu)^2+2\mu(M-\mu)-M$.
Since $\operatorname{Var}(M)\le\mu$, the triangle inequality
and the Cauchy--Schwarz inequality give
\[
\begin{aligned}
\mathbb E[|M(M-1)-\mu^2|]
&\le\mathbb E[(M-\mu)^2]+2\mu\,\mathbb E[|M-\mu|]+\mathbb E[M]\\
&\le\operatorname{Var}(M)
+2\mu\,\mathbb E[|M-\mu|]+\mathbb E[M]\\
&\le\mu+2\mu\sqrt{\operatorname{Var}(M)}+\mu\\
&\le2\mu^{3/2}+2\mu
=O(\mu^{3/2}+\mu).\qedhere
\end{aligned}
\]
\end{clmproof}

Using $|e^{-x}-e^{-y}|\le|x-y|$ for $x,y\ge0$,
the triangle inequality, \eqref{equ:lambda}, and
\Cref{clm:mm-1}, we obtain
\begin{align*}
\mathbb E\left|
e^{-4M(M-1)/n}-e^{-2\lambda}
\right|
&\le
\mathbb E\left|
\frac{4M(M-1)}n-2\lambda
\right|\\
&\le
\frac4n\,\mathbb E\left|M(M-1)-\mu^2\right|
+\left|\frac{4\mu^2}n-2\lambda\right|\\
&=
O\left(
\frac{\mu^{3/2}}n+\frac{\mu}{n}+n^2p^2
\right)
=o(1),
\end{align*}
where the last equality follows from $\mu=o(n^{2/3})$
and $p=o(n^{-4/3})$.
Thus we proved that 
$\mathbb E\left|
\mathbb E[(-1)^W\mid |E(G)|]-e^{-2\lambda} \right|=o(1)$.
Finally, using
$\mathbf 1_{\{W\text{ even}\}}
=(1+(-1)^W)/2$, we have
\begin{align*}
\Pr(|E(G)|\text{ even},\,W\text{ even})
&=\mathbb E(\mathbf 1_{|E(G)|\text{ even}}\mathbf 1_W)\\
&=\mathbb E(\mathbf 1_{|E(G)|\text{ even}}(1+(-1)^W)/2)
\end{align*}

Then we use $\mathbb E[X]=\mathbb E[\mathbb E[X\mid M]]$ and obtain the following
\begin{align*}
&=\frac12\mathbb E\left[
\mathbf 1_{\{|E(G)|\text{ even}\}}
\bigl(1+\mathbb E[(-1)^W\mid |E(G)|]\bigr)
\right]\\
&=\Pr(|E(G)|\text{ even})
\frac{1+e^{-2\lambda}}2+o(1).
\end{align*}
The binomial parity identity proved earlier gives
\[
\Pr(|E(G)|\text{ even})
=\frac{1+(1-2p)^N}{2}.
\]
Substituting this into the preceding
expression and applying
\eqref{eq:42-parity} proves
\[
\Pr(G\text{ is MPF})
=\frac{[1+(1-2p)^N][1+e^{-2\lambda}]}4
+o(1).
\]
\end{proof}

\section{Open problems}\label{sec:open}
We close the paper with some open questions:

\begin{op}
Is $\StrictPrimeMPF$ $\DP$-complete?
The $\NP$-hardness and $\coNP$-hardness established in
\Cref{cor:strict-prime} do not imply $\DP$-hardness.
\end{op}

\begin{op}
\label{prob:remaining-target-classes}
What is the complexity of $\ExactMPF$ on planar graphs
and on graphs of maximum degree at most $\Delta$,
for each fixed $\Delta\geq 3$?
In particular, is the problem $\NP$-complete on cubic graphs?
What is its complexity on connected $k$-regular graphs
for each fixed $k\geq 3$?
How about for connected regular graphs when
the valency is allowed to vary?
\end{op}

\begin{op}
What is the complexity of $\ExactMPF$ on chordal,
split, and interval graphs?
In particular, is the problem polynomial-time
decidable on chordal graphs?
\end{op}

\begin{op}
Which strongly regular graphs admit exact
matrix-product factorizations?
Can they be characterized in terms of their
parameters $(N,k,\lambda,\mu)$?
\end{op}

\begin{op}
Which vertex-transitive graphs admit exact matrix-product factorizations?
\end{op}

\begin{op}
What is the complexity of $\ExactMPF$ on graphs of each fixed treewidth at least two, or of bounded rankwidth or clique-width?
More generally, is the problem fixed-parameter tractable when parameterized by the target's treewidth, rankwidth, clique-width, or maximum degree?
What is its parameterized complexity with respect to the edge counts or adjacency-matrix ranks of the factors?
\end{op}

\begin{op}
What is the complexity of $\ExactMPF$ when both factors are required to be connected, bipartite, regular, planar, of bounded degree, isomorphic, or members of prescribed graph classes?
\end{op}

\begin{op}
Given a graph $G$ and a specified singular adjacency matrix $B$, what is the complexity of deciding whether there exists an adjacency matrix $C$ such that
$A_G=BC$?
The problem is polynomial-time decidable when $B$ is nonsingular, since $C=B^{-1}A_G$ is uniquely determined, and when $B$ is a perfect-matching matrix by \Cref{prop:specified-matching}.
\end{op}

\begin{op}
Given a factorable graph $G$, what is the
complexity of finding a factorization
$A_G=A_HA_K$ that minimizes
$|E(H)|+|E(K)|$, $\max\{\Delta(H),\Delta(K)\}$, or
$\max\{\operatorname{rank}A_H,
       \operatorname{rank}A_K\}$?
\end{op}

\begin{op}
For each fixed integer $r\geq 3$, what is the
complexity of deciding whether a graph $G$
admits a factorization
$A_G=A_{H_1}A_{H_2}\cdots A_{H_r}$?
How does the complexity change when $r$ is
part of the input, encoded in unary?
\end{op}


\section*{Data Availability} No datasets were generated or analysed during the current study.
\section*{Declarations}
The authors declare no conflict of interest.

\bibliographystyle{plainurlnat}
\bibliography{ref}
\nocite{*}
\newpage
    
\end{document}